\documentclass[authoryear,preprint,review,12pt]{elsarticle}

\usepackage{amsmath}
\usepackage{amssymb}
\usepackage{bm}
\usepackage{setspace}
\usepackage{booktabs}
\usepackage{graphicx}
\usepackage{hyperref}
\usepackage{lineno}
\usepackage{xcolor}
\DeclareRobustCommand{\rev}[1]{{#1}}

\begin{document}
\begin{frontmatter}

\title{An iterative remapping--projection method for divergence-free and Reynolds-stress-consistent synthetic turbulence generation}

\author[inst1]{Hongyuan Lin}
\author[inst1]{Yi Liu}
\author[inst1]{Shizhao Wang\corref{cor1}}
\cortext[cor1]{Corresponding author}
\ead{wangsz@lnm.imech.ac.cn}
\affiliation[inst1]{organization={LNM, Institute of Mechanics, Chinese Academy of Sciences}, city={Beijing}, postcode={100190}, country={China}}

\begin{abstract}
This short letter aims to present an iterative remapping-projection method for generating divergence-free and Reynolds-stress-consistent synthetic turbulence. Conventional local Cholesky mappings directly introduce divergence errors, while existing single-step methods struggle to find a realization satisfying both the statistical constraint of target Reynolds stresses and the divergence-free kinematic constraint. To address this issue, our method alternates between a remapping operator to recalibrate second-order statistics and a Helmholtz projection operator to eliminate divergence. Starting from a standard Cholesky-mapped random Fourier field, the iteration rapidly approaches the intersection of the constraint sets while preserving the spatial flow structure. Evaluated across 16 inhomogeneous anisotropic analytical cases and a turbulent channel flow, the method reduces the divergence error to machine precision by projection, and suppresses the relative Reynolds-stress error by over an order of magnitude within ten iterations. The additional computational cost of the alternating iteration remains below that of the initial Fourier synthesis. The method can be applied to eddy-resolving simulations and fundamental turbulence research.

\end{abstract}



\end{frontmatter}

\section{Introduction}
\label{sec:introduction}

Synthetic turbulence generation is widely used in numerical simulations, for example to prescribe turbulent inflow conditions for eddy-resolving simulations \citep{Wu2017inflow,Roidl2013} and to predict broadband noise \citep{Ewert2011CAA,Ananthan2023}. It also provides an important means of investigating turbulence physics: tailored vortices can construct coherent structures to test turbulence theories \citep{Shen2024designing}, as well as to examine processes such as scalar mixing and particle dispersion \citep{Awasthi2026scalar,Chatelain2026spatio}. Across these applications, a central challenge is to generate velocity fields that satisfy prescribed physical constraints without introducing non-physical features \citep{patruno2018systematic,ferrante2004robust}.

Synthetic turbulence generation methods include the random Fourier method (RFM) \citep{bechara1994stochastic,Kraichnan1970Diffusion}, the synthetic-eddy method (\citealp{Jarrin2006a,kroger2018generationa};\rev{\citealp{penttinen2015fully}}), digital-filtering methods \citep{klein2003digital} and, recently, machine-learning methods \citep{kim2021unsupervised,yousif2023transformer,lin2026mdcfno}. The RFM synthesizes turbulence by superposing random Fourier modes, gaining widespread use due to its compact form and intrinsic divergence-free nature \citep{Kraichnan1970Diffusion, guo2023efficient}. The RFM has subsequently been extended to inhomogeneous, anisotropic and non-Gaussian turbulence \citep{shur2014synthetic,Warnecke2026ensemble}, particularly for large-eddy-simulation inflow conditions, with physical-space transformations and rescaling used to match prescribed Reynolds-stress tensors \citep{guo2023efficient,patterson2021assessing,yu2014fully}.

However, both the kinematic divergence-free constraint and the statistical reconstruction remain subject to appreciable errors in practice. \citet{SaadSutherland2016comment} analysed the divergence error caused by spatial discretisation and introduced a correction consistent with the discrete operators. \citet{patterson2021assessing} showed that random-phase sampling can produce deviations of approximately \(30\%\) between the generated and target Reynolds stresses, and proposed screening many random-number sets to select the closest match. Our previous work examined the effects of the wavenumber range and distribution on statistical consistency \citep{lin2026evaluation,lin2026uniform}. More critically, under inhomogeneous anisotropic conditions, the corresponding mapping causes the generated field to violate the divergence-free constraint even when the base field is exactly divergence-free; the resulting divergence error is typically \(O(10^{-1})\) \citep{guo2023efficient}. 

Several approaches have been proposed to generate divergence-free, inhomogeneous anisotropic synthetic fields. \citet{smirnov2001random} introduced a method based on coordinate transformations and length-scale rescaling to reduce divergence error in fields with prescribed Reynolds stresses. For strongly inhomogeneous or anisotropic flows, \citet{yu2014fully} generated divergence-free fields by taking the curl of a vector potential.
\rev{Although strictly divergence-free, this approach requires time-consuming pointwise eigen-decompositions \citep{guo2023efficient} and is subject to constraints ensuring real-valued solutions \citep{yu2014fully}.}
\citet{patruno2018systematic} emphasised the importance of the divergence-free constraint and proposed a method for generating homogeneous velocity fields.
\citet{guo2023efficient} \rev{proposed an efficient and low-divergence method that uses the local Cholesky reconstruction tensor to re-establish turbulence correlation functions. Its inverter version reduces anisotropy-induced divergence, while residual divergence associated with spatial inhomogeneity may remain}.
\citet{ying2026generalized} developed a generalized synthetic-inflow method for divergence-free inhomogeneous turbulence, using covariance eigenmodes and phase optimization to improve the simultaneous preservation of solenoidality and target spectral properties.
These methods effectively enhance synthetic turbulence modelling, thereby broadening the scope of applications.
Nevertheless, existing methods often lead to construction failure under over-restrictive conditions \citep{patruno2018systematic,yu2014fully}, or retain residual divergence errors \citep{smirnov2001random,guo2023efficient,patterson2021assessing}.
At a fundamental level, the divergence-free constraint is a kinematic requirement from mass conservation that governs the wavevector and velocity orientations of each mode, whereas the target Reynolds stress is a statistical constraint on directional modal amplitudes and correlations. Bound to the same random vector, the kinematic and statistical constraints are intrinsically coupled. Searching for a single-step realization that satisfies both constraints within an infinite-dimensional random parameter space is therefore challenging.

To decouple these constraints, the kinematic and statistical constraints are treated separately rather than in a single-step realization. We propose an iterative remapping-projection method, enforcing the divergence-free constraint via the projection operator and the Reynolds-stress target via the remapping operator. Alternating between these operators drives the flow field toward the intersection of both constraint spaces while preserving the flow field structure. The remainder of this paper is organized as follows. Section~\ref{sec:method} formulates the proposed iterative remapping--projection method and discusses its computational complexity. Section~\ref{sec:numerics} defines the divergence and Reynolds-stress error measures and describes the analytical and channel-flow test cases. Section~\ref{sec:results} evaluates the accuracy, robustness, convergence behaviour, and computational efficiency of the method, together with its performance for turbulent channel flow. Finally, Section~\ref{sec:conclusions} summarizes the main findings and conclusions.

\section{Method formulation}
\label{sec:method}

\subsection{Random Fourier method and Cholesky mapping}
\label{sec:method_fourier_cholesky}

The basic random Fourier method (RFM) is used to generate a homogeneous isotropic base field. The target Reynolds stresses are then imposed through a local Cholesky factorisation, yielding an initial inhomogeneous anisotropic velocity field \citep{shur2014synthetic}. Cartesian index notation with the Einstein summation convention is adopted throughout.

The homogeneous isotropic field \(v_i(\boldsymbol{x})\) is formed by superposing \(N\) random Fourier modes \citep{bechara1994stochastic,lin2026uniform},
\begin{equation}
  v_i(\boldsymbol{x})
  =
  \sum_{n=1}^{N}
  a^{(n)}\sigma_i^{(n)}
  \cos\left(\kappa_j^{(n)}x_j+\phi^{(n)}\right).
  \label{eq:fourier_base}
\end{equation}
Here, \(a^{(n)}\) is the mode amplitude determined by the prescribed spectrum, \(\boldsymbol{\kappa}^{(n)}\) are wavevectors uniformly distributed on the unit sphere (azimuthal angle uniform on \([0,2\pi]\), polar angle with density \(\sin\theta/2\)), \(\boldsymbol{\sigma}^{(n)}\) is the unit polarisation vector normal to \(\boldsymbol{\kappa}^{(n)}\), and \(\phi^{(n)}\) is a random phase. The transverse condition is
\begin{equation}
\sigma_i^{(n)}\kappa_i^{(n)}=0 .
\label{eq:transversality}
\end{equation}
The orientation angle of \(\boldsymbol{\sigma}^{(n)}\) and the phase are both uniformly distributed on \rev{\([0,2\pi]\)}.

An inhomogeneous anisotropic synthetic field \(u_i(\boldsymbol{x})\) is then obtained through the local linear Cholesky mapping
\begin{equation}
  u_i(\boldsymbol{x})
  =
  L_{ij}(\boldsymbol{x})v_j(\boldsymbol{x}).
  \label{eq:cholesky_reconstruction}
\end{equation}
This mapping imposes the prescribed Reynolds-stress tensor \(R_{ij}(\boldsymbol{x})\) on the homogeneous isotropic base field. Because \(R_{ij}\) is symmetric positive definite, it has a unique lower-triangular Cholesky factor \(L_{ij}\), which may be written as
\begin{equation}
  L_{ij}(\boldsymbol{x})
  =
  \begin{pmatrix}
  \sqrt{R_{11}} & 0 & 0\\[2pt]
  R_{21}/L_{11} & \sqrt{R_{22}-L_{21}^{2}} & 0\\[6pt]
  R_{31}/L_{11} & (R_{32}-L_{21}L_{31})/L_{22} &
  \sqrt{R_{33}-L_{31}^{2}-L_{32}^{2}}
  \end{pmatrix}.
  \label{eq:cholesky_tensor}
\end{equation}

\subsection{Alternating remapping and projection}
\label{sec:method_projection_remapping}

In principle, the transverse condition in \eqref{eq:transversality} makes the Fourier base field divergence-free, whereas the Cholesky reconstruction in \eqref{eq:cholesky_reconstruction} enforces the prescribed Reynolds stresses. As discussed above, however, several coupled error sources prevent both properties from being achieved simultaneously by a single-step generation in practice. 

Therefore, we decouple the divergence-free constraint from Reynolds-stress consistency instead of seeking a random modal realisation that satisfies both at once. Equation~\eqref{eq:cholesky_reconstruction} provides an initial inhomogeneous anisotropic field \(u_i^{(0)}\). A fixed-point iteration is then defined by alternating a projection operator \(\mathcal{P}\) and a remapping operator \(\mathcal{M}\), thereby approaching the intersection of the divergence-free and Reynolds-stress-consistent constraints.

The projection operator \(\mathcal{P}\) maps a velocity field onto the divergence-free subspace. Here \(\mathcal{P}\) is the Helmholtz projection, consistent with the Fourier representation in \eqref{eq:fourier_base}; in wavenumber space it takes the form
\begin{equation}
  \bigl[\widehat{\mathcal{P}u_i}\bigr](\boldsymbol{\kappa})
  =
  \left(\delta_{ij}-\frac{\kappa_i \kappa_j}{\kappa_\ell \kappa_\ell}\right)
  \widehat{u}_j(\boldsymbol{\kappa}),
  \qquad \boldsymbol{\kappa}\ne\boldsymbol{0},
  \label{eq:helmholtz_projection}
\end{equation}
where \(\widehat{(\cdot)}\) denotes the spatial Fourier transform and \(\kappa_i\) is a wavevector component; the zero-wavenumber mode is left unchanged. \rev{In the numerical implementation, the projection is constructed using the Fourier symbol of the discrete derivative operator.} This operator removes the longitudinal velocity component at every non-zero wavenumber, \rev{so the projected field satisfies the corresponding discrete divergence-free constraint.}

The remapping operator \(\mathcal{M}^{(m)}\) calibrates the current second moments to their target values through a pointwise linear transformation while preserving the phase and spatial fluctuation structure of each realisation. For the velocity field \(u_i^{(m)}(\boldsymbol{x})\) at iteration \(m\), it is defined by
\begin{equation}
  \bigl[\mathcal{M}^{(m)}u_i^{(m)}\bigr](\boldsymbol{x})
  =
  L_{ik}(\boldsymbol{x})
  \,\bigl[L^{(m)}(\boldsymbol{x})\bigr]_{kj}^{-1}
  \,u_j^{(m)}(\boldsymbol{x}),
  \label{eq:reynolds_remapping}
\end{equation}
where \(L_{ik}(\boldsymbol{x})\) is the Cholesky factor of the target Reynolds-stress tensor \(R_{ij}(\boldsymbol{x})\), and \(L^{(m)}_{kj}(\boldsymbol{x})\) is the Cholesky factor of the local Reynolds-stress tensor \(\langle u_i^{(m)}u_j^{(m)}\rangle(\boldsymbol{x})\) of the current field. Here \(\langle\cdot\rangle\) denotes the averaging operation used to estimate the ensemble mean: the analytical cases are averaged along the statistically homogeneous directions \((x_2,x_3)\), whereas the channel-flow case is averaged along the wall-parallel directions \((x,z)\). \rev{Since such homogeneous directions are often present in canonical turbulent flows, plane averaging is commonly used. For flows lacking them, the ensemble mean is instead estimated by averaging over multiple random realisations at the same spatial location.}

The operators \(\mathcal{P}\) and \(\mathcal{M}^{(m)}\) enforce different constraints: the former ensures the kinematic divergence-free constraint, whereas the latter calibrates the statistical second moments. Applying either operator alone perturbs the other constraint: projection modifies the Reynolds stresses, while remapping reintroduces divergence. An alternating iteration is therefore adopted
\begin{equation}
  u_i^{(m+1)}
  =
  \mathcal{P}\bigl[\mathcal{M}^{(m)}u_i^{(m)}\bigr],
  \qquad m=0,1,\ldots,N_{\mathrm{iter}}-1,
  \label{eq:fixed_point_iteration}
\end{equation}
where the initial field \(u_i^{(0)}\) is given by \eqref{eq:cholesky_reconstruction} and \(N_{\mathrm{iter}}\) is the number of iterations. Remapping \(\mathcal{M}^{(m)}\) is applied before projection \(\mathcal{P}\) in every iteration, so the resulting field \(u_i^{(m+1)}\) always satisfies the discrete divergence-free constraint. This ordering reflects the physical consideration that non-physical divergence generally has more severe consequences for subsequent computations than a mismatch in the second-order statistics \citep{shur2014synthetic}; placing the projection last therefore ensures a strictly divergence-free output field.

\subsection{Numerical implementation and computational complexity}
\label{sec:computational_complexity}

Because the output of every iteration has been projected, its divergence error remains at machine precision throughout the alternating process. Convergence therefore need only be assessed from the Reynolds-stress error. In the numerical implementation, the iteration is typically terminated when the Reynolds-stress error falls below a specified tolerance or when the maximum iteration count \(N_{\mathrm{iter}}\) is reached. The criterion is specified below in the corresponding result sections.

Finally, consider the computational complexity. Let \(N_{\mathrm p}\) be the number of grid points and \(N\) the number of Fourier modes. The initial Fourier synthesis requires \(\mathcal{O}(NN_{\mathrm p})\) operations. Within each remapping step, the pointwise Cholesky factorisation and \(3\times3\) matrix--vector multiplication cost \(\mathcal{O}(N_{\mathrm p})\), while the FFT-based projection costs \(\mathcal{O}(N_{\mathrm p}\log N_{\mathrm p})\). The leading cost of \(N_{\mathrm{iter}}\) alternating iterations is therefore \(\mathcal{O}\bigl(N_{\mathrm{iter}}N_{\mathrm p}\log N_{\mathrm p}\bigr)\), whose ratio to the initial Fourier-synthesis cost scales as \(N_{\mathrm{iter}}\log N_{\mathrm p}/N\). In the present cases, \(N_{\mathrm{iter}}\) is typically no greater than \(20\), whereas \(N\) is of order \(500\); the additional cost of the alternating iterations is consequently lower than that of the initial synthesis.
\rev{The Cholesky factorization requires positive definiteness. In the channel-flow case, the cell-centered grid avoids directly factorizing the zero-stress tensor at the walls, and the sampled target tensors are well-conditioned. To support potential direct evaluations at the zero-stress walls, a minor diagonal regularization (of the order of \(10^{-12}\) relative to the local stress magnitude) is applied before factorization as a safeguard.}

\section{Error metrics and numerical setup}
\label{sec:numerics}

\subsection{Divergence error and Reynolds-stress error}
\label{sec:numerics_errors}

The divergence and Reynolds-stress errors measure satisfaction of the kinematic and statistical constraints, respectively. Let \(\|\cdot\|_{\Omega}\) denote the spatial root-mean-square norm over the evaluation region \(\Omega\). The magnitude of any second-order tensor, including the velocity gradient and Reynolds-stress tensors, is evaluated using its Frobenius norm. The divergence error is defined as
\rev{
\begin{equation}
  \varepsilon_\nabla^{(m)}
  =\frac{\left\|D_i u_i^{(m)}\right\|_\Omega}
         {\left\|D_j u_i^{(m)}\right\|_\Omega}.
  \label{eq:divergence_error}
\end{equation}
The divergence error is evaluated from the grid velocity field using
second-order centered differences, with the discrete derivative defined as
\begin{equation}
  D_j u_i(\boldsymbol{x})
  =\frac{u_i(\boldsymbol{x}+h_j\boldsymbol e_j)
       -u_i(\boldsymbol{x}-h_j\boldsymbol e_j)}{2h_j}.
  \label{eq:central_difference}
\end{equation}
Here, \(h_j\) is the grid spacing in direction \(j\), and
\(\boldsymbol e_j\) is the corresponding unit vector. The numerator
and denominator in Eq. \eqref{eq:divergence_error} are evaluated over
the same region. Other discrete derivative operators may also be used
to evaluate this metric. All results reported here use the above
centered-difference operator.}
This definition normalises the root-mean-square divergence by that of the full velocity gradient and therefore requires no external velocity or length scale. The normalisation corresponds to the divergence error discussed by \citet{guo2023efficient}. A value of \(\varepsilon_\nabla^{(m)}=0\) indicates a velocity field that is exactly divergence-free in the discrete sense; larger values signify a stronger divergent component relative to the overall velocity-gradient magnitude.

The Reynolds-stress error is defined as
\begin{equation}
  \varepsilon_R^{(m)}
  =
  \frac{\|C_{ij}^{(m)}-R_{ij}\|_{\Omega}}
  {\|R_{ij}\|_{\Omega}} ,
  \label{eq:epsilon_R}
\end{equation}
where \(C_{ij}^{(m)}(\boldsymbol{x})=\langle u_i^{(m)}u_j^{(m)}\rangle(\boldsymbol{x})\) is the local Reynolds-stress tensor of the velocity field after iteration \(m\). The averaging operator \(\langle\cdot\rangle\) is evaluated as described in \S~\ref{sec:method_projection_remapping}. This measure quantifies the statistical bias associated with a finite realisation, consistent with the finite-realisation error discussed by \citet{patterson2021assessing}. Because \(\varepsilon_R\) is a relative error, it is reported below as a percentage. A value of \(\varepsilon_R^{(m)}=0\) indicates exact agreement between the local second moments at iteration \(m\) and the target Reynolds stresses.

\subsection{Numerical setup}
\label{sec:numerics_setup}

The numerical assessment comprises two classes of test case. Following \citet{guo2023efficient}, the first prescribes target Reynolds-stress fields with different degrees of inhomogeneity and anisotropy to quantify the reductions in divergence and Reynolds-stress errors. The inhomogeneity of the target tensor is prescribed by
\begin{equation}
  R_{ij}(x_1)
  =
  \overline{R}_{ij}[1-A_0\cos\left(\frac{2\pi x_1}{L_1}\right)]
  \label{eq:target_stress_distribution}
\end{equation}
where \(L_1\) is the domain length in the \(x_1\) direction and \(\overline{R}_{ij}\) is a homogeneous reference tensor. The value \(A_0=0\) gives a homogeneous condition. For \(A_0>0\), the target Reynolds stresses vary only along \(x_1\) and remain homogeneous in \(x_2\) and \(x_3\). Because the inhomogeneity defined by \eqref{eq:target_stress_distribution} is applied to every tensor component, the modulation changes the spatial amplitude distribution without altering the directional characteristics.

The anisotropic reference tensors are listed in table~\ref{tab:target_tensors}, where \(R_0=0.25\). All tensors satisfy \(\overline{R}_{ii}=12R_0\) and hence have the same spatially averaged turbulent kinetic energy, \(k=\overline{R}_{ii}/2=6R_0\).

\begin{table}
  \centering
  \caption{Reynolds-stress tensors $\overline{R}_{ij}/R_0$ used in the analytical test cases ($\overline{R}_{13} = \overline{R}_{23} = 0$ for all cases).}
  \label{tab:target_tensors}
  \begin{tabular}{lccccl}
    \toprule
    Condition & $\overline{R}_{11}/R_0$ & $\overline{R}_{22}/R_0$ & $\overline{R}_{33}/R_0$ & $\overline{R}_{12}/R_0$ & Characteristic \\
    \midrule
    Isotropic & 4  & 4 & 4 & $0$  & Equal normal stresses \\
    Type A    & 10 & 1 & 1 & $0$  & One dominant normal stress \\
    Type B    & 7  & 4 & 1 & $0$  & Three unequal normal stresses \\
    Type C    & 5  & 5 & 2 & $0$  & Two equal dominant stresses \\
    Type D    & 8  & 1 & 3 & $-2$ & Non-zero shear stress $\overline{R}_{12}$ \\
    \bottomrule
  \end{tabular}
\end{table}

The first class contains 16 anisotropic cases formed by combining types A--D with \(A_0=0,0.2,0.5\) and \(0.8\), together with one homogeneous isotropic case. For \(A_0=0\), the four tensors represent homogeneous anisotropic turbulence; for \(A_0>0\), they are both anisotropic and inhomogeneous along \(x_1\). Except for the parameter sweeps over spatial resolution and finite-mode sampling conducted later for representative conditions, all 17 cases use a uniform \(256^3\) grid, \(N=500\) Fourier modes and a random seed of \(42\).

The second class uses Reynolds-stress profiles obtained from direct numerical simulation (DNS) of fully developed channel flow at \(Re_\tau\simeq178\) as the target statistics \citep{kim1987turbulence,moser1999direct}. The domain is \(4\pi\delta\times2\delta\times2\pi\delta\), where \(\delta\) is the channel half-height, and is discretised on a \(128\times96\times64\) grid with \(N=500\) and a random seed of \(42\).
\rev{To handle the non-periodic wall-normal direction, mirror-symmetric extension across the walls is used to construct a doubled periodic auxiliary domain, following the extension principle used in ghost-cell treatments \citep{blazekCFD}. The Fourier projection is applied on this auxiliary domain, and the projected field is then restricted back to the original channel while preserving the imposed reflection symmetry and wall-normal impermeability condition.}
This case tests the compatibility of the target DNS Reynolds stresses and the divergence-free constraint in complex wall turbulence. The aim is not to reproduce the DNS computational grid, but to determine on a coarser grid whether alternating iteration can simultaneously satisfy the target DNS stress profiles and divergence-free constraint.

\section{Results and discussion}
\label{sec:results}

\subsection{Baseline error analysis}
\label{sec:results_baseline_errors}

\begin{figure}
  \centering
  \includegraphics[width=0.98\textwidth]{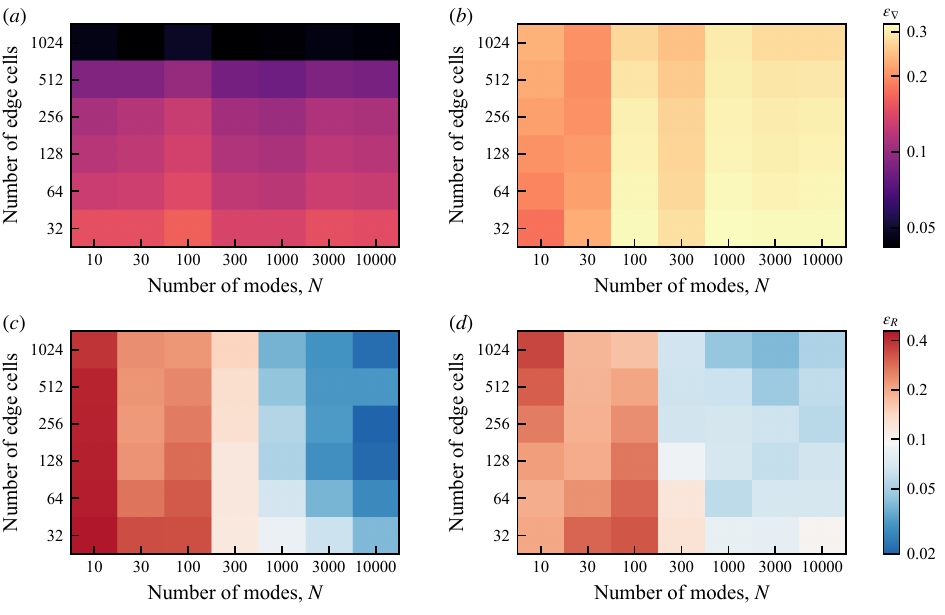}
  \caption{Baseline errors of the Cholesky reconstruction in the mode number and grid-resolution parameter space. Panels (a,b) show the divergence error, while panels (c,d) show the Reynolds-stress error. The left column corresponds to the homogeneous-isotropic condition and the right column to the inhomogeneous-anisotropic condition (Type D, \(A_0=0.8\)).}
  \label{fig:baseline_errors}
\end{figure}

As discussed above, grid discretisation and finite-mode sampling produce both divergence and Reynolds-stress errors, while the inhomogeneous anisotropic mapping introduces an additional divergence error. We therefore quantify the baseline errors of the conventional Cholesky reconstruction in \eqref{eq:cholesky_reconstruction} for both homogeneous isotropic condition and inhomogeneous anisotropic condition (type D, \(A_0=0.8\)); the results are shown in figure~\ref{fig:baseline_errors}.
Comparison of the divergence errors \(\varepsilon_\nabla\) in figures~\ref{fig:baseline_errors}(a,b) shows the additional error introduced by the inhomogeneous anisotropic mapping. For a representative configuration with 256 grid points in each direction and \(N=1000\) modes, the divergence error is \(\varepsilon_\nabla=0.103\) for the homogeneous isotropic field and \(\varepsilon_\nabla=0.309\) for the inhomogeneous anisotropic field, approximately three times as large. By contrast, the Reynolds-stress errors \(\varepsilon_R\) in figures~\ref{fig:baseline_errors}(c,d) differ less substantially: they are \(5.43\%\) and \(6.86\%\) under the homogeneous isotropic and inhomogeneous anisotropic conditions, respectively. Thus, the mapping itself contributes an additional divergence error, while its effect on Reynolds-stress consistency is weaker.

The two errors respond fundamentally differently to changes in the numerical parameters. Figures~\ref{fig:baseline_errors}(c,d) show a consistent decrease in Reynolds-stress error with both grid refinement and increasing mode count. At a fixed resolution of 1024 grid points in each direction, increasing \(N\) from \(100\) to \(10000\) reduces \(\varepsilon_R\) from \(22.3\%\) to \(2.21\%\) for the homogeneous isotropic field and from \(16.9\%\) to \(5.23\%\) for the inhomogeneous anisotropic field. The Reynolds-stress error is therefore dominated by the statistical bias associated with finite-mode and finite-grid sampling. This is consistent with \citet{patterson2021assessing}, who identified the finite number of modes and finite sampling of the random-number set as the principal sources of Reynolds-stress bias. In contrast, figures~\ref{fig:baseline_errors}(a,b) show that the divergence error varies non-monotonically with the numerical parameters and depends strongly on the homogeneity of the target field. Under homogeneous isotropic conditions, the divergence error is lower and decreases markedly with grid refinement: at fixed \(N=1000\), increasing the resolution from 32 to 1024 grid points in each direction reduces \(\varepsilon_\nabla\) from \(0.138\) to \(0.043\), because the finer grid decreases the discrete-gradient error. Under inhomogeneous anisotropic conditions, however, grid refinement produces only a limited improvement, indicating that the divergence error is then dominated by gradients of the mapping rather than by grid discretisation. Furthermore, at a fixed resolution of 256 grid points in each direction, increasing \(N\) from \(100\) to \(10000\) raises \(\varepsilon_\nabla\) from \(0.215\) to \(0.304\) for the inhomogeneous anisotropic field. The larger velocity gradients associated with the high-wavenumber modes amplify the divergence introduced by the inhomogeneous mapping, consistent with the observations of \citet{guo2023efficient}.

A single-step generation method effectively searches an infinite-dimensional random space for one realisation that satisfies both statistical consistency and the divergence-free constraint. Figure~\ref{fig:baseline_errors} shows, however, that the Reynolds-stress and divergence errors of a single-step Cholesky reconstruction respond in opposite directions to the same parameter, such as the mode count, thereby aggravating the coupling between the constraints. Parameter adjustment alone cannot readily satisfy both constraints in a single forward construction. This observation directly motivates the iterative remapping--projection method introduced here.

\subsection{Accuracy and robustness across anisotropic and inhomogeneous cases}
\label{sec:results_robustness}

\begin{figure}
  \centering
  \includegraphics[width=0.98\textwidth]{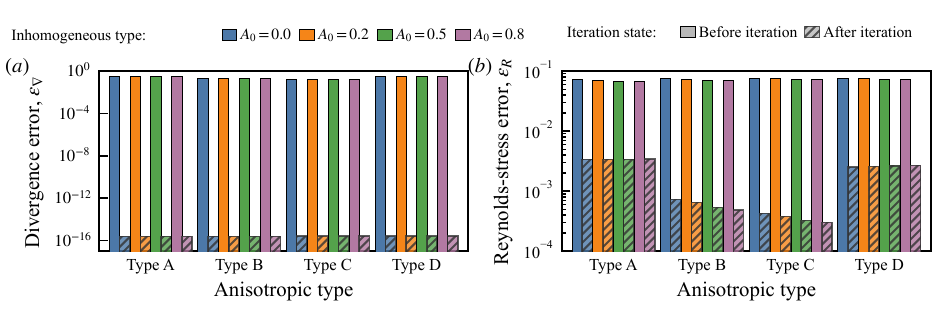}
  \caption{Constraint errors before and after iteration for the analytical test cases with a \(256^3\) grid and \(N=500\). Panels (a,b) show the divergence and Reynolds-stress errors, respectively. For each anisotropic tensor type and inhomogeneity amplitude \(A_0\), the filled bar denotes the initial Cholesky reconstruction and the hatched bar denotes the field after application of the iterative remapping--projection method.}
  \label{fig:robustness_ratio}
\end{figure}

To assess performance across different degrees of inhomogeneity and forms of anisotropy, we systematically evaluate the 16 cases formed from the four anisotropic reference tensors and four inhomogeneity amplitudes defined in \S~\ref{sec:numerics_setup}. Figure~\ref{fig:robustness_ratio} compares the divergence and Reynolds-stress errors in the initial state and after eight iterations.
Across all 16 conditions, eight iterations reduce the divergence error from \(0.152\leq\varepsilon_\nabla^{(0)}\leq0.310\) to machine precision (\(10^{-16}\), as shown in figure~\ref{fig:robustness_ratio}(a)). Concurrently, the relative Reynolds-stress error decreases from \(6.73\%\leq\varepsilon_R^{(0)}\leq7.71\%\) to \(0.0298\%\leq\varepsilon_R^{(8)}\leq0.342\%\) (figure~\ref{fig:robustness_ratio}(b)). The error ratio \(\varepsilon_R^{(8)}/\varepsilon_R^{(0)}\) is below \(0.051\) in every case, corresponding to a reduction of approximately \(95\%\) or more.
The alternating iteration is therefore effective over the full range of anisotropy and inhomogeneity considered. The Helmholtz projection at the end of every iteration constrains the divergence error to machine precision, so convergence is governed primarily by the decrease in Reynolds-stress error. 
Figure~\ref{fig:robustness_ratio}(b) further shows that the choice of anisotropic state has a minimal impact on the final Reynolds-stress error, though Types A and D yield slightly larger residuals than Types B and C. This is attributed to sampling sensitivity under dominant normal stress in Type A and off-diagonal constraints from shear stress $\overline{R}_{12}$ in Type D.

\begin{figure}
  \centering
  \includegraphics[width=0.98\textwidth]{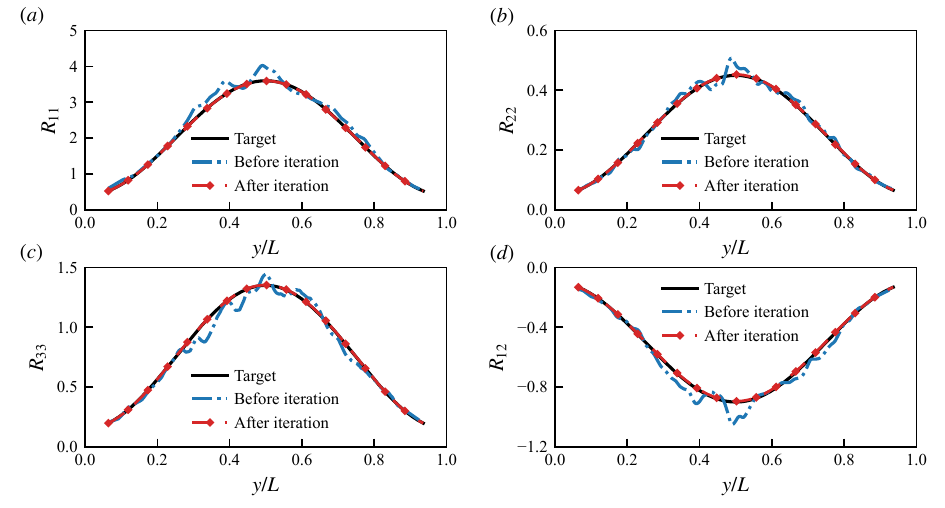}
  \caption{Recovery of Reynolds-stress profiles in the representative type D case with \(A_0=0.8\), a \(256^3\) grid and \(N=500\). The panels show \(R_{11}\), \(R_{22}\), \(R_{33}\) and \(R_{12}\), respectively; in each panel, the target profile is compared with the initial Cholesky field and the field after application of the remapping--projection iterative method.}
  \label{fig:reynolds_profiles}
\end{figure}

The Reynolds-stress profiles along the inhomogeneous direction $x_1$ for the Type D case at $A_0=0.8$ are presented in figure~\ref{fig:reynolds_profiles}, illustrating the error reduction. The initial Cholesky field captures the overall variations of \(R_{11}\), \(R_{22}\), \(R_{33}\) and \(R_{12}\), but visible discrepancies remain at local peaks and in the shear component. After remapping--projection iterations, all four profiles approach their target curves closely. At the local peak of \(R_{11}\), for example, the initial field differs from the target by approximately \(8\%\), whereas the post-iteration discrepancy is below \(1\%\). The peak discrepancy in \(R_{12}\) similarly decreases from approximately \(12\%\) to below \(2\%\). Thus, the alternating iteration reduces not only the global Reynolds-stress error but also the mismatch in the prescribed local second-order statistics.

\subsection{Convergence and efficiency analysis}
\label{sec:results_representative_case}

\begin{figure}
  \centering
  \includegraphics[width=0.98\textwidth]{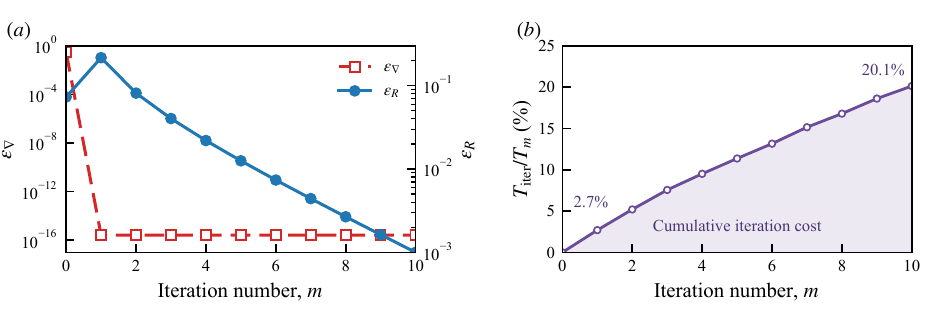}
  \caption{Remapping--projection iteration behaviour for the representative \rev{inhomogeneous anisotropic} case. Panel (a) shows the evolution of the divergence error \(\varepsilon_\nabla^{(m)}\) and Reynolds-stress error \(\varepsilon_R^{(m)}\) over ten iterations. Panel (b) shows the cumulative time fraction \(T_{\mathrm{iter}}^{(m)}/T^{(m)}\) as the number of projected iterations increases.}
  \label{fig:iteration_convergence}
\end{figure}

The convergence and computational efficiency of the iterative remapping-projection method are examined using the representative inhomogeneous anisotropic case (Type D, \(A_0=0.8\)). Its initial divergence and Reynolds-stress errors are \(\varepsilon_\nabla^{(0)}=0.301\) and \(\varepsilon_R^{(0)}=7.31\%\), respectively. \rev{To benchmark against existing methods, we reproduced the inverter version of the low-divergence method of \citet{guo2023efficient}. Evaluated under the unified metric (Eq.~\ref{eq:divergence_error}), this formulation reduces the divergence error to \(\varepsilon_\nabla = 0.118\).} As shown in figure~\ref{fig:iteration_convergence}(a), the projection operation in the first iteration immediately reduces the divergence error to machine precision, \(\varepsilon_\nabla^{(1)}=2.71\times10^{-16}\). The projection, however, modifies the second-order statistics of the velocity field, causing a transient increase in the Reynolds-stress error. This response illustrates the coupling between the divergence-free constraint and statistical consistency.

During the subsequent iterations, Cholesky remapping progressively recalibrates the second-order statistics, while the Helmholtz projection at the end of each iteration continues to ensure a strictly divergence-free velocity field. All post-projection divergence errors consequently remain of order \(10^{-16}\). After the first iteration, the Reynolds-stress error decreases monotonically: it reaches \(\varepsilon_R^{(4)}=2.20\%\) at iteration 4 and \(\varepsilon_R^{(7)}=0.44\%\) at iteration 7, more than one order of magnitude below its initial value, before decreasing further to \(\varepsilon_R^{(10)}=0.100\%\) at iteration 10. These results show that the alternating iteration guides the field smoothly towards a state satisfying both the discrete divergence-free constraint and a high degree of statistical consistency.

Figure~\ref{fig:iteration_convergence}(b) quantifies computational efficiency through the fraction of the total time attributable to the additional iterations. Here \(T_{\mathrm{iter}}^{(m)}\) is the additional time between generation of the initial Cholesky field and completion of the projection at iteration \(m\), while \(T^{(m)}\) is the total time including the initial Fourier synthesis and Cholesky reconstruction. The first iteration accounts for only \(T_{\mathrm{iter}}^{(1)}/T^{(1)}=2.7\%\) of the total time. At iteration 7, where the error has decreased by more than one order of magnitude, this fraction is \(15.2\%\); even at iteration 10, it is only \(20.1\%\). The alternating iterations therefore remain inexpensive relative to the initial Fourier synthesis. \rev{As shown in Figure~\ref{fig:iteration_convergence}, the iterative correction achieves discrete divergence-free fields and improved Reynolds-stress matching with a modest additional cost relative to the initial synthesis.}

\subsection{Channel-flow application}
\label{sec:results_channel_case}

Target data from DNS of wall-bounded channel flow are employed to evaluate the scheme under realistic turbulence statistics. The numerical configuration is given in \S~\ref{sec:numerics_setup}. The initial Cholesky-reconstructed field has a divergence error of \(\varepsilon_\nabla^{(0)}=0.355\) and a Reynolds-stress error of \(\varepsilon_R^{(0)}=14.0\%\). Once the iteration begins, the divergence error after every projection is reduced to approximately \(10^{-16}\). The Reynolds-stress error decreases to \(\varepsilon_R^{(10)}=1.32\%\) after 10 alternating iterations and to \(\varepsilon_R^{(18)}=0.956\%\) after 18 iterations, satisfying the prescribed convergence criterion \(\varepsilon_R<1.0\%\). More iterations are required than for the idealised analytical cases because the DNS stress profiles contain near-wall peaks and the local sample covariance is more strongly anisotropic; additional iterations are therefore needed to bring the Reynolds-stress error below the same threshold.

\begin{figure}
  \centering
  \includegraphics[width=0.98\textwidth]{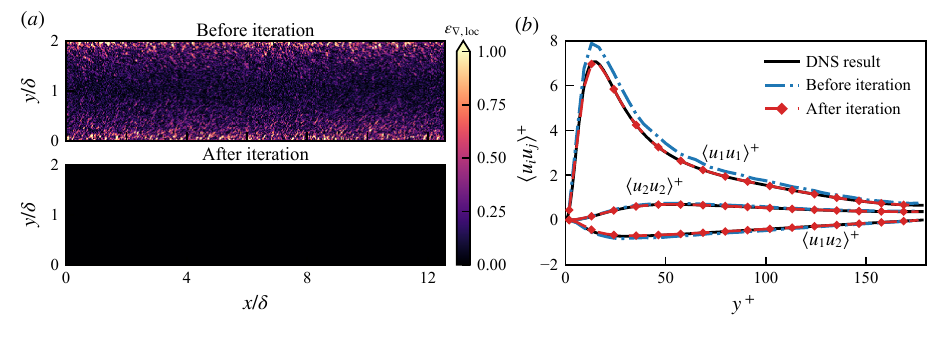}
  \caption{\rev{Divergence error and Reynolds-stress recovery before and after iteration. Panel (a) compares the normalised local divergence error before and after iteration on an \(x/\delta\)--\(y/\delta\) section. Panel (b) compares the DNS target profiles with the reconstructed Reynolds stresses before iteration and at the stopping iteration.}}
  \label{fig:channel_convergence_spectrum}
\end{figure}

Figure~\ref{fig:channel_convergence_spectrum}(a) compares the spatial distributions of the local normalized divergence error before and after iteration. \rev{This quantity corresponds to Eq.~\eqref{eq:divergence_error} evaluated locally, retaining the same full-domain denominator but removing the spatial averaging in the numerator.}
The initial field contains substantial non-physical divergence in the high-shear near-wall region, where the local normalized error reaches \(O(10^{-1})\). After iteration, the divergence error throughout the field is at double-precision machine precision, with no discernible region of non-zero divergence. Figure~\ref{fig:channel_convergence_spectrum}(b) compares the DNS target profiles with the Reynolds-stress components of the reconstructed fields before and after iteration as functions of the wall coordinate \(y^+\). Although the initial Cholesky-reconstructed field captures the overall trends of the stresses, it shows clear discrepancies at the near-wall peaks and the extrema of the shear stress. Alternating iteration reduces the global Reynolds-stress error and corrects these local statistical features.

\begin{figure}
  \centering
  \includegraphics[width=0.98\textwidth]{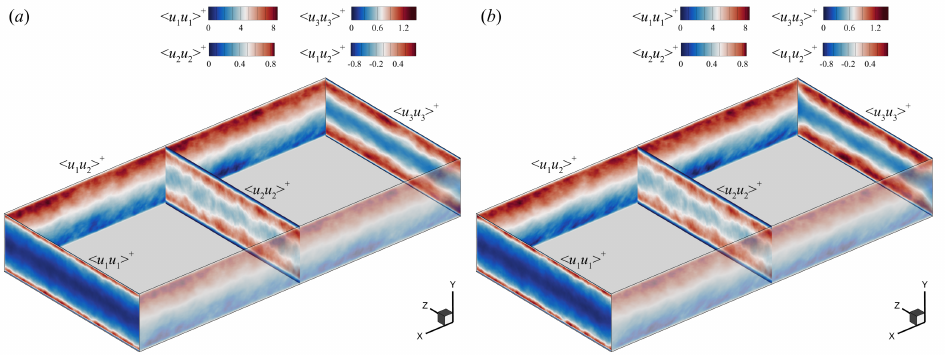}
  \caption{Spatial distributions of Reynolds-stress components in the channel-flow benchmark before and after iteration. Panels (a,b) show the fields before and after application of the proposed method, respectively.}
  \label{fig:channel_reynolds_3d}
\end{figure}

Figure~\ref{fig:channel_reynolds_3d} compares the three-dimensional distributions of the Reynolds-stress components over the channel domain. As the field is adjusted from a non-divergence-free to a strictly divergence-free state, the iterative remapping--projection method preserves the principal spatial organisation of the wall turbulence: the near-wall stress concentration, the gradual decay towards the channel centre and the reversal in sign of the shear stress across the centreline all remain intact. Nor does the reconstructed field exhibit conspicuous spatial smoothing caused by excessive averaging or overly strong constraints. It is shown that the proposed method is applicable to wall turbulence with realistic statistics.

\section{Conclusions}
\label{sec:conclusions}

We propose an iterative remapping--projection method for generating inhomogeneous and anisotropic synthetic turbulence that simultaneously satisfies a target Reynolds-stress tensor and the kinematic divergence-free constraint. The method assigns divergence-free and Reynolds-stress consistency to two separate operators and alternates them, progressively approaching the intersection of their constraint sets.
The proposed method is assessed for 16 analytical anisotropic cases spanning different inhomogeneity amplitudes and for one channel-flow case based on direct numerical simulation statistics. In every case, projection immediately reduces the divergence error to machine precision. 
Across the analytical cases, the relative Reynolds-stress error decreases by more than one order of magnitude within eight alternating iterations, while the additional cost is less than 20\% of the total cost.
In the channel-flow case, the Reynolds-stress error decreases by more than one order of magnitude after ten iterations, while the principal spatial organisation of the wall turbulence is preserved.
The proposed method provides a numerical route for generating inflow and initial conditions for eddy-resolving simulations and turbulence studies.

\section*{Acknowledgments}
This work is supported by NSFC the Excellence Research Group Program for multiscale problems in nonlinear mechanics (Grant No.12588201), the National Natural Science Foundation of China (No.12425207), and the Chinese Academy of Sciences Project for Young Scientists in Basic Research (Grant No. YSBR-087).

\section*{Declaration of generative AI and AI-assisted technologies in the manuscript preparation process}
During the preparation of this work the authors used Gemini in order to improve readability, grammar, and language. After using this tool, the authors reviewed and edited the content as needed and take full responsibility for the content of the published article.

\bibliographystyle{elsarticle-harv}
\bibliography{ref}

\end{document}